\documentclass[runningheads]{llncs}
\usepackage[T1]{fontenc}
\usepackage{lmodern}
\PassOptionsToPackage{hyphens}{url}
\usepackage{amsmath,amssymb,booktabs,graphicx,url,microtype,cite}
\usepackage[hidelinks]{hyperref}
\usepackage{orcidlink}
\hypersetup{pdftitle={Shared Blind Spots in Hypergraph Classification: Prioritizing Human Review of Author Labels},pdfauthor={Maciej Hendzel, Katarzyna Pyrtek, Julia Zaprzalska}}
\title{Shared Blind Spots in Hypergraph Classification: Prioritizing Human Review of Author Labels}
\titlerunning{Shared Blind Spots in Hypergraph Classification}
\author{
Maciej~Hendzel\inst{1}\,\orcidlink{0000-0002-9594-1545}
\thanks{Corresponding author: \email{maciej.hendzel@uj.edu.pl}.}
\and
Katarzyna~Pyrtek\inst{2,3}\,\orcidlink{0009-0009-2073-5171}
\and
Julia~Zaprzalska\inst{4}\,\orcidlink{0009-0005-2344-4792}
}

\authorrunning{M. Hendzel et al.}

\institute{
Institute of Applied Computer Science, Jagiellonian University,\\
ul. prof. Stanis\l awa \L ojasiewicza 11, 30-348 Krak\'ow, Poland
\and
National Information Processing Institute,\\
al. Niepodleg\l o\'sci 188 B, 00-608 Warsaw, Poland
\and
Faculty of Mathematics, Informatics and Mechanics,\\
University of Warsaw, ul. Banacha 2, 02-097 Warsaw, Poland
\and
Faculty of Biology, Adam Mickiewicz University,\\
ul. Uniwersytetu Pozna\'nskiego 6, 61-614 Pozna\'n, Poland
}

\newcommand{\MixCrossPct}{1.88}

\newcommand{\MixGiantPct}{81.18}
\newcommand{\MixBoundaryN}{3,133}

\newcommand{\MixMajorityAcc}{58.33}
\newcommand{\MixBaseAcc}{90.99}
\newcommand{\MixSameAcc}{98.98}
\newcommand{\MixBoundaryAcc}{77.63}

\newcommand{\MixBoundaryUncertainty}{20.25}
\newcommand{\MixBoundaryJSD}{14.97}
\newcommand{\MixBoundaryCeiling}{44.8}

\begin{document}
\maketitle
\begin{abstract}
When only a fraction of automatically assigned author labels can be checked, which authors should be reviewed? We compare uncertainty with disagreement between three representations of the Ludzie Nauki collaboration network. The three label-propagation models retain the same gaps in training labels. With 10\% training and 10\% validation labels, reviewing 10\% of test authors by uncertainty finds 80.3\% of errors, compared with 13.6\% by disagreement. Prioritizing components without training labels and sampling within groups finds 73.7\%. Within components containing training labels, uncertainty still finds more errors, 66.2\% versus 48.7\%. Its advantage persists among authors with cross-class collaborators. These results identify a shared failure mechanism and the additional review value of uncertainty. Errors are discrepancies with publication-derived reference labels.
\end{abstract}

\section{Introduction}
A research-information system may infer missing author disciplines from collaboration records. When thousands of assignments are produced, only some can be checked. Comparing several classifiers and reviewing their disagreements seems reasonable, but shared errors may remain hidden behind identical answers.

We study this problem using Ludzie Nauki (LN; \emph{People of Science}), a portal operated by Poland's National Information Processing Institute, integrating sources including POL-on and the Polish Scientific Bibliography \cite{ln}. Each publication links its authors into a group through which known labels can inform predictions for other authors.

We combine label propagation \cite{zhou2003} with hypergraph walks \cite{chitra,zhou2006} and incidence-line expansion \cite{line}. Graph uncertainty \cite{gpn,damke}, committee selection \cite{committee}, error detection \cite{hendrycks} and selective classification \cite{selective} motivate comparing their review value. We explain their shared information gaps, then test whether uncertainty helps beyond identifying missing labels, including at cross-class contacts.

\section{Data and Evaluation Task}
We start with 250,000 publications (2017–2024) and 2,265,290 person–publication records. We restrict the study to three disciplines: technical informatics and telecommunications, law, and physical sciences. After deduplicating author–publication relations, 19,223 publications remain. We exclude 949 publications linked to more than 30 persons, leaving 18,274 publications for constructing reference labels. Publications with identical author lists are treated as distinct records.

For each author, we aggregate votes across these 18,274 publications. Each publication contributes one vote per author, divided equally among its selected disciplines. For example, a law–informatics publication contributes 0.5 to each class. The class with the highest total becomes the author's reference label, with ties resolved by discipline-code order. These labels reflect publication profiles rather than independently verified specialisms.

To construct the collaboration network, we remove 4,782 single-author publications, which contribute to reference labels but create no coauthorship links. The resulting network contains 13,492 publications and 73,979 author–publication incidences, each representing one author's participation in one publication. All 45,005 authors are retained, including 677 isolates. The network has 1,864 connected components.

We generate 30 class-stratified splits (seeds 1000–1029), using 10\% of authors for training, approximately 10\% for validation, and 36,003 for testing. Nested training subsets of 5\% and 20\% are also evaluated. Models access the full collaboration structure but not publication disciplines or text. Validation selects model parameters and review rules; test labels serve only for evaluation. To control for publication overlap, we also derive links and reference labels from disjoint publication subsets.

\section{Three Ways to Propagate the Same Labels}
\subsection{Representing Collaboration}
A publication is a \emph{hyperedge} connecting its authors. The incidence matrix $B\in\{0,1\}^{n\times m}$ records $n$ authors and $m$ retained papers, with $B_{ve}=1$ when $v$ participates in $e$. Then $d_v=\sum_e B_{ve}$ counts $v$'s papers and $k_e=\sum_v B_{ve}$ counts $e$'s authors. We use diagonal matrices $D_v=\operatorname{diag}(d_1,\ldots,d_n)$ and $D_e=\operatorname{diag}(k_1,\ldots,k_m)$.

Each transition matrix $P$ has rows summing to one. For author-based representations, $P_{vu}$ weights author $u$'s score in the calculation for $v$. Equivalently, it is the probability of a walk from $v$ to $u$.

The \emph{clique representation} connects every pair of distinct authors on each paper. If two authors share several papers, their edge weight counts those papers. Its matrices are
\begin{equation}
 A_C=BB^\top-D_v,\qquad P_C=D_C^{-1}A_C,\qquad
 D_C=\operatorname{diag}(s_1,\ldots,s_n),
 \label{eq:clique}
\end{equation}
where $\top$ denotes transpose and $s_v=\sum_{u\ne v}(A_C)_{vu}=\sum_{e:B_{ve}=1}(k_e-1)$. Subtracting $D_v$ removes self-links. Dividing by $s_v$ makes each row sum to one. Crucially, $s_v$ counts coauthor occurrences across papers, whereas $d_v$ counts papers. The normalizing matrix is therefore $D_C$, not $D_v$.

The \emph{hypergraph walk} first chooses one of an author's papers uniformly, then chooses an author on that paper uniformly. Its transition matrix is
\begin{equation}
 P_H=D_v^{-1}BD_e^{-1}B^\top.
 \label{eq:hypergraph}
\end{equation}
Here $d_v$ normalizes paper choice and $k_e$ author choice, allowing a return to the starting author. This equals two steps on the bipartite author--publication (star) graph; star therefore supplies no additional model here.

For papers $\{a,b\}$ and $\{a,c,d\}$, author $a$ has $d_a=2$ but $s_a=3$. Clique gives weight $1/3$ to each coauthor. The hypergraph weights to $a,b,c,d$ are $5/12$, $1/4$, $1/6$, $1/6$. Isolates receive identity transitions; the inverses above apply only to non-isolated rows.

The \emph{incidence-line representation} has one state per participation $(v,e)$ \cite{line}. A move changes either the paper or the author, while retaining the other,
\begin{equation}
 (P_L)_{(v,e),(u,f)}=
 \frac{\mathbf{1}\{(v,e)\ne(u,f)\ \text{and}\ (v=u\ \text{or}\ e=f)\}}
 {d_v+k_e-2}.
 \label{eq:line}
\end{equation}
The indicator $\mathbf{1}\{\cdot\}$ equals one when its condition holds. The positive denominator counts $d_v-1$ other papers and $k_e-1$ other authors; retained papers have $k_e\geq2$.

\subsection{Computing Class Scores}
For each training author, the corresponding row of $Y\in\{0,1\}^{n\times3}$ contains one in the observed class and zeros elsewhere. Validation and test rows are zero. We set $Y_C=Y_H=Y$. For the line representation, $Y_L$ copies an author's row to each of that author's participation states.

For $r\in\{C,H,L\}$, the raw score matrix satisfies
\begin{equation}
 \begin{aligned}
 F_r&=(1-\alpha)Y_r+\alpha P_rF_r\\
    &=(1-\alpha)\sum_{t=0}^{\infty}\alpha^tP_r^tY_r,
 \qquad 0<\alpha<1.
 \end{aligned}
 \label{eq:diffusion}
\end{equation}
The first line combines observed labels with neighbouring scores. The labels in $Y_r$ remain fixed, but training authors' output scores do not. The implementation solves this linear system directly. The second line expresses its solution as contributions along walks of length $t$, discounted by $\alpha^t$, with $P_r^0$ the identity. Convergence follows because $P_r$ is row-stochastic and $\alpha<1$.

Let $g_{r,c}(v)$ be author $v$'s raw score for class $c$. For $C$ and $H$, it is $(F_r)_{vc}$. For $L$, we average participation scores,
\[
 g_{L,c}(v)=\frac{1}{d_v}\sum_{e:B_{ve}=1}(F_L)_{(v,e),c}.
\]
An isolate retains its entry of $Y$. Define the total score $m_r(v)=\sum_{j=1}^{3}g_{r,j}(v)$. Normalization gives
\begin{equation}
 p_{r,c}(v)=
 \begin{cases}
 g_{r,c}(v)/m_r(v),&m_r(v)>0,\\
 \pi_c,&m_r(v)=0,
 \end{cases}
 \label{eq:normalize}
\end{equation}
where $\pi_c$ is the training-set frequency of class $c$. We predict the class with the largest score, using class order to break ties. These scores sum to one but are not calibrated probabilities of correctness.

\subsection{Why the Models Can Make the Same Error}
Every term in Eq.~\eqref{eq:diffusion} is nonnegative. A class therefore has a positive raw score for an author if and only if a training author of that class is reachable within the component. All three representations preserve this reachability.

Without training labels in a component, all raw scores are zero. Every model uses $\pi$ and assigns the training majority class, irrespective of the hidden labels. With training labels from only one class, that class receives normalized score one. The models can again make the same error, now without score ambiguity. A class absent from a labelled component's training labels cannot be predicted there. Label availability is observable before review; the absence of an author's reference class is identifiable only afterwards.

\section{Selecting Authors for Review}
Validation macro-F1, the average F1 over three classes, selects a base classifier from $C,H,L$ with $\alpha\in\{0.2,0.5,0.8,0.95\}$. All review rules select authors for checking against this same classifier's fixed assignments. Differences therefore measure selection value.

\emph{Predictive uncertainty} measures ambiguity in the base classifier's scores. Let $p_{(1)}(v)\geq p_{(2)}(v)$ be the two largest entries of its vector $p(v)$. We consider one minus the margin, $1-[p_{(1)}(v)-p_{(2)}(v)]$, one minus the maximum, $1-p_{(1)}(v)$, and normalized entropy $\mathsf H(p(v))/\log3$. Here $\mathsf H(p)=-\sum_{c=1}^{3}p_c\log p_c$, with natural logarithms and $0\log0=0$. Validation selects the measure finding most errors among its top 10\% of authors. Denote this selected score by $u(v)$; larger values mean earlier review.

\emph{Representation disagreement} compares the three models, each with its own validation-selected $\alpha$. For their score vectors $p_C(v),p_H(v),p_L(v)$, normalized Jensen--Shannon divergence (JSD) \cite{js} is
\begin{equation}
 J(v)=\frac{\mathsf H(\bar p(v))-\frac13\sum_{r\in\{C,H,L\}}\mathsf H(p_r(v))}{\log3},
 \qquad \bar p(v)=\tfrac13\sum_{r\in\{C,H,L\}}p_r(v).
 \label{eq:js}
\end{equation}
Identical score vectors give $J(v)=0$, including when all three are ambiguous. Thus uncertainty within one prediction and disagreement between predictions are different signals.

Ranking ties use a common label-independent random key. Supplementary controls compare mixtures of uncertainty and disagreement under matched validation searches.

A \emph{label-availability control} prioritizes authors in components without training labels, sampling uniformly within each group. We calculate expected errors exactly. A second control preserves uncertainty ordering within groups. Whole-pool uniform sampling is the random baseline.

A budget fraction $b$ allows checking $K_b=\lfloor bN\rfloor$ of $N$ test authors. If the selected authors contain $e_b$ of the base classifier's $E$ errors,
\begin{equation}
 \operatorname{capture}(b)=\frac{e_b}{E},\qquad
 R_{\rm retained}(b)=\frac{E-e_b}{N-K_b}.
 \label{eq:review}
\end{equation}
Capture is the fraction of errors selected; retained error is their frequency among unchecked authors, or selective risk \cite{traub2024}. Review precision is $e_b/K_b$, and capture is bounded by $\min(1,K_b/E)$. The main budget is 10\%. We evaluate selection, not the success of subsequent human correction.

\section{Results}

All three representations achieve approximately 91\% accuracy (Table~\ref{tab:classification}). Their predicted classes differ for only 0.698\% of test authors, and 96.5\% of the base classifier's errors are shared by all three. Agreement therefore leaves most errors undetected.

\begin{table}[!htbp]
\caption{Test accuracy (\%, mean $\pm$ standard deviation) and mean macro-F1 over 30 evaluations. Main models are validation-tuned; the disjoint-publication control fixes $\alpha=0.8$. One-hop uses only direct coauthors' training labels, with prior fallback.}
\label{tab:classification}
\centering\small
\setlength{\tabcolsep}{4pt}
\begin{tabular}{lrrrr}
\toprule
&\multicolumn{2}{c}{Main task}&\multicolumn{2}{c}{Disjoint publications}\\
Model & Accuracy & F1 & Accuracy & F1\\
\midrule
Clique & $90.95 \pm 0.28$ & 0.8924 & $76.36 \pm 0.90$ & 0.7381 \\
$P_H$ / two-step star & $91.00 \pm 0.30$ & 0.8930 & $76.43 \pm 0.89$ & 0.7391 \\
Incidence-line & $90.92 \pm 0.28$ & 0.8923 & $76.28 \pm 0.91$ & 0.7377 \\
One-hop clique & $74.54 \pm 0.31$ & 0.6883 & $62.03 \pm 0.60$ & 0.5185 \\
Training prior & $51.82 \pm 0.00$ & 0.2275 & $48.58 \pm 0.28$ & 0.2180 \\
\bottomrule
\end{tabular}

\end{table}

\begin{figure}[!t]
\centering
\includegraphics[width=\textwidth]{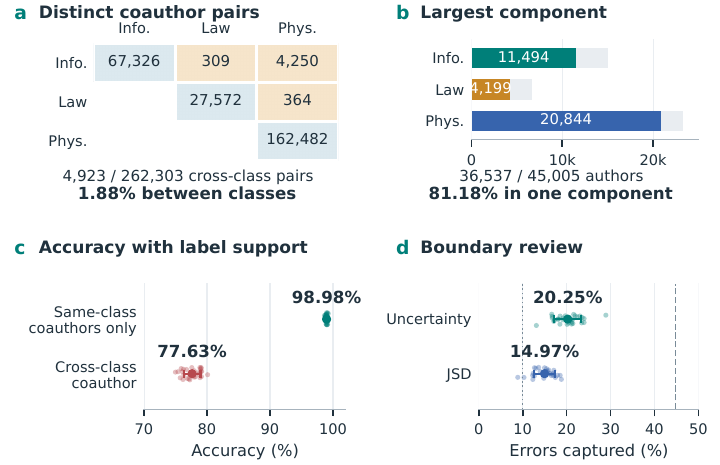}
\caption{Network composition and difficulty. (a) Distinct coauthor pairs; Info. abbreviates technical informatics and telecommunications. (b) Authors inside (colour) and outside (grey) the largest component. (c) Accuracy with training labels in the component. (d) Separate 10\% boundary review. Dotted/dashed lines mark random capture/budget ceiling; points show 30 splits and bars one standard deviation.}
\label{fig:mixing}
\end{figure}

This accuracy must be interpreted alongside the network's class composition. Although the largest component contains \MixGiantPct\% of authors and all three classes, only \MixCrossPct\% of distinct coauthor pairs join different reference classes (Fig.~\ref{fig:mixing}). A rule assigning each component its most frequent training class reaches \MixMajorityAcc\%, compared with \MixBaseAcc\% for the selected classifier. Local structure therefore matters beyond component membership.

The \MixBoundaryN{} authors with a differently labelled coauthor form a retrospective \emph{boundary} group, defined from reference labels only for evaluation. In components with training labels, accuracy is \MixSameAcc\% without such coauthors and \MixBoundaryAcc\% with them. Global accuracy thus combines easy and substantially harder cases. These contacts do not independently establish interdisciplinarity.

Components without training labels contain 2,374.3 of the mean 3,244.5 errors, or 73.2\%. A further 38.1 errors occur where training labels exist but omit the author's reference class. The shared information restriction derived above thus explains most errors.

\begin{figure}[!htbp]
\centering
\includegraphics[width=\textwidth]{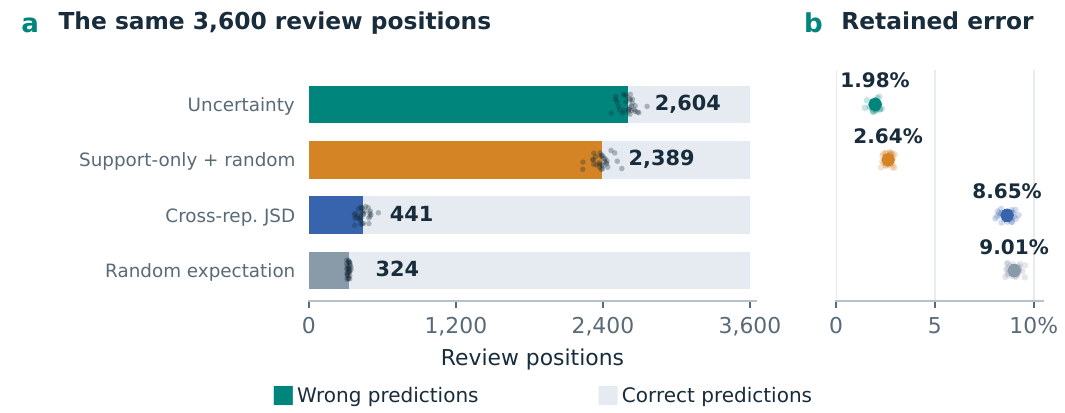}
\caption{Use of 3,600 review positions. Coloured/pale segments count incorrect/correct assignments. Points show 30 splits, with exact expectations for random policies. Retained error uses conditional 95\% intervals. ``Support-only + random'' is the label-availability control.}
\label{fig:review}
\end{figure}

Selecting 3,600 authors by uncertainty finds $2{,}603.6\pm63.5$ errors, or 80.3\%, leaving 1.98\% error among unchecked authors. JSD finds $441.2\pm47.0$ errors, or 13.6\%, leaving 8.65\% retained error (Fig.~\ref{fig:review}). The label-availability control finds 2,389.1 errors in expectation, or 73.7\%. Uncertainty therefore adds about 215 errors found at the same budget beyond prioritizing components without labels.

Prioritizing components without labels while retaining uncertainty order selects exactly the same authors as uncertainty alone in all 30 primary splits. However, after those components are excluded, a separate 10\% review budget still captures \textbf{66.2\% of errors by uncertainty versus 48.7\% by JSD}, compared with 10.0\% randomly.

For boundary authors in components with training labels, a separate 10\% budget captures \MixBoundaryUncertainty\% of errors by uncertainty and \MixBoundaryJSD\% by JSD, without retuning. The mean maximum possible capture is \MixBoundaryCeiling\%. The advantage is smaller in this harder group and does not establish that most of its errors can be found. Both subgroup budgets are allocated independently of the global review queue.

A control builds links and reference labels from disjoint publication halves. Ten partitions, each with three label splits, use 10\% training labels and $\alpha=0.8$. Evaluation covers 7,787--7,997 authors with labels and links. Cohort and label supply also change, preventing attribution of the accuracy decrease to about 76\% solely to removing overlap.

Uncertainty captures 30.4\% of errors versus 8.6\% for JSD, leaving 18.23\% versus 23.94\% retained error. The mean capture ceiling is 42.4\%. Review precision remains 71.7\%, compared with 72.3\% in the main task. A larger total error count limits capture at the same budget. Mixtures and boundary analyses were not repeated here.

Percentages average per-split ratios; spreads are standard deviations. The 95\% $t$ intervals use 30 main splits or ten publication-partition means, describing variation on these data rather than independent networks. The post-hoc boundary analysis retains the original models and rankings.

\section{Conclusions}
The models can assign the same incorrect class because they share incomplete training labels. In components without labels, identical fallback predictions make agreement uninformative. Uncertainty finds more errors at a fixed budget, including in components with labels and among authors with cross-class collaborators. It also improves on selection by label availability alone.

Machine intelligence supporting human review should therefore be evaluated by the errors recovered at the intended capacity. Here, errors are discrepancies with publication-derived labels. Independent checks of author identities and disciplines, followed by expert review, are needed to establish practical correction value.

\ifdefined\ApprovedInterestStatement
\paragraph{Disclosure of Interests.} \ApprovedInterestStatement
\fi
\bibliographystyle{splncs04-unsrt}
\bibliography{refs}
\end{document}